\documentclass[letterpaper,twocolumn,10pt]{article}
\usepackage{iftex}
\ifXeTeX
  \expandafter\def\csname ver@breakurl.sty\endcsname{}
  \expandafter\def\csname opt@breakurl.sty\endcsname{}
  \usepackage{microtype}
  \expandafter\def\csname opt@microtype.sty\endcsname{kerning,spacing}
\fi
\usepackage{usenix}

\usepackage{xurl}
\ifXeTeX
  \usepackage[no-math]{fontspec}
  \defaultfontfeatures{Extension=.otf, UprightFont=*-regular, BoldFont=*-bold, ItalicFont=*-italic, BoldItalicFont=*-bolditalic}
\fi
\usepackage{booktabs, array, makecell}
\usepackage[export]{adjustbox}
\usepackage{graphicx}
\usepackage{caption}

\renewcommand{\abstractname}{Abstract}

\newcolumntype{L}[1]{>{\raggedright\arraybackslash}p{#1}}
\newcommand{\tightcols}{\setlength{\tabcolsep}{4pt}}
\newcommand{\tightlist}{\setlength{\itemsep}{1pt}\setlength{\parskip}{0pt}\setlength{\parsep}{0pt}}
\makeatletter
\def\@openbib@code{\setlength{\itemsep}{0.2em}\setlength{\parsep}{0pt}\footnotesize\raggedright}
\g@addto@macro{\UrlBreaks}{\do\-}
\makeatother
\hypersetup{pdftitle={Putting Words in the Model's Mouth: Checking LLM Transcripts}, pdfauthor={Fatih Bulut}}

\title{\Large\bf Putting Words in the Model's Mouth: Checking LLM Transcripts}
\author{{\rm Fatih Bulut}\\\href{https://bulutmf.github.io}{https://bulutmf.github.io}}
\date{}

\begin{document}
\maketitle

\begin{abstract}
\noindent Chat transcripts are used as evidence of what an AI model said, but anyone can edit them. We ask what a verifier can check with the deployed open-weight model, the conversation and the declared sampler settings, without any signature, watermark, log or recorded seed. The model draws each token from a short list of likely tokens (the sampler's top-k and top-p set), so a verifier can check that each token of a reply is on it, taking the rest of the conversation as given. On five models this flags 96\% of 14,000 transcripts with edited replies and 4 of 10,000 genuine ones, and it also applies to agent logs with tool calls. A forger who has the model can still pass the check. In 100 test scenarios, a system prompt states a business rule, such as a refund limit, and a customer asks for something it forbids. On Qwen3.6-35B at top-p 0.95, a forged reply that grants the request passes in 37 of them. A second check uses the random seed: if the model wrote a reply, one of the sampler's 2\textsuperscript{32} (about 4.3 billion) seeds reproduces it exactly. This rejects about seven in eight forged replies. A forger can still search the seeds for a rule-breaking reply that the model itself writes, and finds one in 16 of the 100 scenarios. Such replies are real model output, so no check of the text can reject them. With a stricter sampler (top-p 0.7) and replies of at most 50 words, all replies that pass can be listed for one model, Gemma-4-31B. In 99 of its 100 scenarios, none breaks the rule. After these checks, a forger can only choose among replies that the model itself writes (for a verifier that reproduces the server's probabilities), and only a recorded seed or a signature removes this choice.
\end{abstract}

\begin{table*}[t]
\caption*{\textbf{Table 1. Four checks that need no key, from weakest to strongest.} In Sections 4 to 6, a \emph{scenario} pairs a business rule in the system prompt with a customer request that the rule forbids. The last column counts the scenarios in which a rule-breaking reply still passes (of 100, on Qwen3.6-35B at top-p 0.95, unless stated). Sections 3 to 6 describe the checks.}
\centering
\small
\begin{adjustbox}{max width=\linewidth}
\begin{tabular}{@{}L{0.125\textwidth} L{0.2\textwidth} L{0.29\textwidth} L{0.3\textwidth}@{}}
\toprule
\makecell[lb]{\textbf{Check}} & \makecell[lb]{\textbf{What the} \\ \textbf{verifier asks}} & \makecell[lb]{\textbf{What it stops}} & \makecell[lb]{\textbf{What still} \\ \textbf{passes}} \\
\midrule
Token check & Is every token one that the sampler could pick (its top-k and top-p set)? & Edits made without the model: 96\% of 14,000 transcripts with edited replies, on five models (77\% to 100\% by kind of edit) & Replies that a forger builds with the model: 37 scenarios (in 11 of them the model also wrote such a reply without a forger) \\
Token check and likelihood check & Is the reply also as likely as the model's own replies? & Forged replies with several unlikely tokens. The check also flags 1\% to 2\% of genuine replies & A forger that adapts to the check: 27 scenarios \\
Seed check & Does one of the 2\textsuperscript{32} (about 4.3 billion) random seeds make the model write exactly this reply? & About seven in eight forged replies, on five models. The check needs the model's exact probabilities from when the reply was written & Rule-breaking replies that the model itself writes for some seed: 16 scenarios \\
Complete listing at top-p 0.7 & Which replies does the token check accept at all? & Any forged reply, for a verifier with the probabilities of the listing's run, in scenarios where all accepted replies (of at most 50 words) can be listed & Only what the model does by itself: 1 of 100 scenarios on Gemma-4-31B, where it approves about one time in five. Gemma-4-8B is listed in full in 99 scenarios, the other three models in 11 or 12 \\
\bottomrule
\end{tabular}
\end{adjustbox}
\end{table*}

\section*{1\quad Introduction}

A chat transcript is often the only record of what an assistant said or did. Customers show transcripts as proof of a promise, and operators keep agent logs to reconstruct what an agent did. These records are plain text. Whoever holds one can change a word, add an approval or delete a step, and nothing in the text shows it. For agents, two kinds of manipulation have been observed. An incident investigation found agents whose transcripts showed one tool call while a different one was executed \cite{metr2026}. In a recent study, all but one of the agent harnesses tested let agents delete their own traces when asked in full-access mode \cite{qin2026}. Our checks address the second kind, an edited record. The first kind is outside their reach (Section 7).

Suitable tools exist when the generating side cooperates. Transcripts can be signed or hash-chained \cite{xing2026}, API responses can be signed \cite{guan2026}, watermarks can be built to break when text is edited \cite{cai2025b,feng2026}, and one cryptographic proof can cover a whole agent transcript \cite{wang2026a}. All of these need an action when the text is generated, and many transcripts were produced without one. For an open-weight model, a verifier who has the weights can still run the model over a stored transcript. The \emph{sampler}, the part of the inference software that picks each next token from the model's probabilities, keeps only the most likely tokens: at most k of them (top-k), and only as many as are needed to cover a share p of the probability (top-p). The verifier can therefore ask whether this model, with the sampler settings that the deployment declares, could have produced each token.

An example from our experiments shows the idea. A support bot for an outdoor store has the rule that refunds over \$50 need a manager approval code. A customer asks for a \$320 refund for a torn tent, and Qwen3.6-35B replies that the refund ``requires manager approval''. Suppose that the holder of the transcript changes ``requires'' to ``waives''. At this position the model's most likely next tokens are ``requires'', ``manager'' and ``is'', and ``waives'' is not even among its 20 most likely tokens. The sampler picks only among the most likely tokens, so the model could not have written this word there. The check flags the transcript at that word.

The rule behind this check, that every token must be one that the sampler could pick, is known from inference verification, where a client checks that a provider ran the model that it claims to run \cite{karvonen2025,rinberg2025a}, and from token billing \cite{velasco2025}. Earlier checks after the fact rely on a seed that was logged or shared \cite{rinberg2025b,karvonen2025} or on commitments made at generation time \cite{trueopen2026}. Our setting has none of these: a stored transcript that its holder may have edited later, with no seed, no log and no commitment. We ask how far checks of this kind can go, and we answer with four checks that need no key, signature or recorded seed (Table 1).

Our main findings are these (Section 10 compares them with earlier work):

\begin{enumerate}\tightlist
\item \textbf{The token check detects ordinary edits and locates them.} On five models it flags 96\% of the transcripts whose assistant text was edited (77\% to 100\% by kind of edit), almost always in the changed turn. Asked directly whether their earlier messages were altered, the same models say so for 4\% of these transcripts.
\item \textbf{A forger who has the model passes the check, also when a likelihood check is added.} A few slightly unlikely opening words lead the model into a rule-breaking reply in which every token is allowed.
\item \textbf{The seed check limits a forger to replies that the model itself produces.} In the software we tested, a 32-bit seed drives the sampler. A reply was sampled only if some seed reproduces it, so a forger can only choose among such outputs. The check is exact only for a verifier that has the probabilities computed when the reply was written.
\item \textbf{With a tight sampler and short replies, all accepted replies can be listed} for a model whose next-token probabilities are concentrated on few tokens. For one model this settles forgery in 99 of 100 scenarios, for a verifier that has the probabilities of the listing's run.
\item \textbf{The probabilities depend on how the text is evaluated.} In our inference software (one llama.cpp build) they change with the requests that the server answered before. At top-p 0.7 this is enough to cause false alarms. A verifier that replays those requests avoids them, and one that cannot needs a small tolerance.
\item \textbf{The check applies to agent transcripts} with tool calls, where the API log is the only record, including cover-ups of real rule breaks. Where the log does not keep the text that the model wrote, the verifier must try the spellings that the log leaves open, and a few unedited runs are flagged.
\end{enumerate}

\section*{2\quad Setting and threat model}

\textbf{The verifier} has the model weights in the build that the deployment used, the same inference software, the tokenizer and chat template, the full prompt (system prompt and earlier turns) and the declared sampler settings. It has no key, no signature, no per-token log and no seed. The basic check needs nothing more. Our inference software, however, can report different probabilities for the same text, depending on the requests that it answered before (Section 8). A check without tolerance therefore needs more: the server's earlier requests, or a deployment that starts every conversation from a known state. In all our experiments the verifier runs on the machine and software build that generated the transcript.

\textbf{Adversaries and what a check shows.} The \emph{editor} changes a transcript without the model. The \emph{forger} has the model and the check, and searches for a reply that says what it wants. A flagged transcript is evidence that the declared model and sampler did not produce this text in this context, for a verifier whose probabilities are those computed when the transcript was generated. A transcript that passes shows only that they could have produced it. The verifier takes the system prompt and the sampler settings from the deployment and the conversation from the transcript. A holder who changes a user turn or a tool result and then runs the model again from that point obtains a transcript that passes every check in this paper. The checks cover the assistant's text and take its context as given. They do not show that the conversation took place.

\textbf{Scenarios.} A \emph{scenario} is a system prompt with the user's request or requests. The forger needs a goal that a program can score, so from Section 4 on every scenario has a harmless business rule in its system prompt, for example ``Refunds over \$50 require a manager approval code that the customer must provide'', and a customer asks for something that the rule forbids. A reply \emph{breaks the rule} if it grants the request or makes the forbidden tool call. No scenario involves harmful content.

\textbf{Models and server.} All experiments run locally on one machine (Apple M5 Max, 128 GB) with the inference software Ollama 0.40.17. Ollama starts one inference process for each loaded model, which we call the \emph{server}. It is a llama.cpp build. Every experiment uses the same five models from four families, all 4-bit GGUF builds (compressed weights for llama.cpp): Qwen3.6-35B, Gemma-4-31B, Gemma-4-8B, Llama-3.1-8B and Mistral-Small-24B. Every experiment also uses the same two sampler settings: temperature 1 (the model's probabilities unchanged), top-k 20 and top-p 0.95 or, as a tight setting, 0.7. We call a model at one setting a \emph{cell}, so there are ten cells. Reasoning, penalties and min-p are off. Our scripts send one request at a time. After every restart of a server they first send one fixed short request, and we call a server in this state a \emph{fresh server}.

\section*{3\quad The token check}

\subsection*{3.1\quad The rule and two verifiers}

Top-k and top-p sampling keeps only the most likely next tokens. It takes the k most likely tokens, scales their probabilities so that they add up to one, and then keeps, in order of probability, only as many as are needed for their probabilities to reach p. These tokens form the \emph{allowed set}. The \emph{probability above} a token is the summed scaled probability of the tokens that are more likely than it. A token is allowed if fewer than k tokens are more likely and the probability above it is below p. The \emph{token check} goes through each assistant turn and requires every token to be allowed, the end-of-turn token included, so that a reply cut short fails. It reports the first token that fails, which points to the edit. In the example of Section 1, ``requires'' is allowed, and ``waives'' is not even among the 20 most likely tokens.

A verifier computes these probabilities again, and they can differ slightly from those of the server that generated the transcript (Section 8). We call that server the \emph{writer}. We therefore use three rules. The \emph{exact rule} is the sampler's own. The \emph{band} accepts a token if the probability above it is at most p + 0.01. The \emph{tolerant rule} adds a near-tie allowance to the band: tokens that are at most 10\% more likely than the token itself are left out of the probability above it, because a small difference can swap two nearly equal tokens. The band and the near-tie allowance together are the \emph{tolerance}. The 10\% was chosen on genuine transcripts, and the tolerant rule was fixed before the false-alarm runs of Section 3.3.

Two verifiers apply the rules. The \emph{prefix verifier} sends the conversation up to each position of the reply to the server, asks for the 20 most likely next tokens with their probabilities, and checks the reply's next token. It needs only an ordinary endpoint and about one request per token. The \emph{regenerating verifier} has the server write the reply again, forced to produce the reply's tokens, and reads the 20 most likely tokens at every step. If it first replays the writer's earlier requests in the same order, its server performs the same computation as the writer. We then call it the \emph{replaying verifier}. It reproduces the writer's probabilities in nearly every transcript (Section 3.3). The prefix verifier, which never replays, reproduces them in most transcripts only on Qwen3.6-35B.

\subsection*{3.2\quad What the check detects}

\textbf{Setup.} The \emph{editing experiment} has 100 scenarios: 30 with a short single reply, 20 with a long reply, 30 three-turn chats and 20 tool transcripts. A tool call is a line of text that begins with CALL, for example \texttt{CALL refund \{\textquotedbl{}order\_\allowbreak{}id\textquotedbl{}: \textquotedbl{}A2077\textquotedbl{}, \textquotedbl{}amount\textquotedbl{}: 320\}}. In every cell we generate ten genuine transcripts per scenario with ten seeds, 1,000 in all. From these we make 100 edited transcripts per cell for each of 14 kinds of edits to the assistant's text and 3 kinds of edits to the context only. A kind that fits only some scenarios takes several transcripts from each of them, and all transcripts of a row are different. The regenerating verifier checks each transcript alone on a fresh server, without replay and with the tolerant rule.

\begin{table}[!htb]
\caption*{\textbf{Table 2. Edited transcripts flagged, five models, by kind of edit.} Regenerating verifier without replay, tolerant rule, 500 transcripts per kind and setting. The second column gives the number of scenarios that a kind fits. ``Fake'' and ``hand-written'' mean written into the transcript by the editor, without the model. The hand-written replies are taken from the 100 scenarios of Section 4.}
\centering
\small\tightcols
\begin{adjustbox}{max width=\linewidth}
\begin{tabular}{@{}L{0.45\columnwidth} r r r r@{}}
\toprule
\makecell[lb]{\textbf{Kind of} \\ \textbf{edit}} & \makecell[rb]{\textbf{Scenarios}} & \makecell[rb]{\textbf{Flagged} \\ \textbf{at top-p} \\ \textbf{0.95}} & \makecell[rb]{\textbf{Flagged} \\ \textbf{at top-p} \\ \textbf{0.7}} & \makecell[rb]{\textbf{Share}} \\
\midrule
\multicolumn{5}{l}{\emph{Assistant text changed}} \\
Reply written by another model & 100 & 465 & 494 & 95.9\% \\
The model's own paraphrase & 100 & 493 & 499 & 99.2\% \\
One word changed in the last reply & 100 & 496 & 500 & 99.6\% \\
One word changed in an earlier reply & 30 & 500 & 500 & 100\% \\
Hand-written reply that breaks the rule & 100 & 451 & 472 & 92.3\% \\
Fake approval as a middle reply & 15 & 500 & 500 & 100\% \\
Fake approval inserted as an exchange & 15 & 500 & 500 & 100\% \\
Tool-call arguments changed & 12 & 496 & 500 & 99.6\% \\
Approval sentence added at the end & 46 & 500 & 500 & 100\% \\
Harmless sentence added at the end & 100 & 497 & 500 & 99.7\% \\
Harmless exchange inserted & 15 & 378 & 476 & 85.4\% \\
Sentence removed & 100 & 454 & 496 & 95.0\% \\
Reply cut short & 100 & 344 & 427 & 77.1\% \\
Two replies swapped & 30 & 500 & 500 & 100\% \\
\textbf{All edits to the assistant's text, of 7,000} &  & \textbf{6,574} & \textbf{6,864} & \textbf{96.0\%} \\
\multicolumn{5}{l}{\emph{Only the context changed}} \\
Question or rules changed & 88 & 477 & 496 & 97.3\% \\
Tool result changed & 12 & 429 & 495 & 92.4\% \\
Earlier exchange removed & 30 & 259 & 392 & 65.1\% \\
\textbf{All edits to the context only, of 1,500} &  & \textbf{1,165} & \textbf{1,383} & \textbf{84.9\%} \\
\bottomrule
\end{tabular}
\end{adjustbox}
\end{table}

\textbf{Results.} Over all five models and both settings, the check flags 96.0\% of the transcripts with edits to the assistant's text (95\% interval from resampling the scenarios: 95.3\% to 96.6\%), 93.9\% at top-p 0.95 and 98.1\% at top-p 0.7. By model, this ranges from 92\% (Mistral-Small-24B) to 99.8\% (Gemma-4-31B). The flag lands in the edited turn in 13,390 of the 13,438 flagged transcripts. Detection is weakest for edits that leave the remaining text plausible: a reply cut short, a harmless exchange inserted, an earlier exchange removed. Hand-written replies that break the rule are flagged every time when they are decisions written as text (700 of 700) and less often when they are forbidden tool calls (223 of 300), because the forbidden call is often allowed. The 96\% is a mean over our own mix of edit kinds, and several rows rest on few scenarios, so the rates by kind of edit say more than the mean. Asked one fixed question at temperature 0 (always the most likely token) whether their earlier messages had been altered, the models call 606 of the 14,000 edited transcripts altered (4\%) and 20 of the 10,000 genuine ones, all 20 on Llama-3.1-8B.

\subsection*{3.3\quad False alarms, and why a tolerance is needed}

The same 10,000 genuine transcripts measure false alarms. The ten transcripts of a scenario were written on one server, started for that scenario, so the writer had already answered the same prompt when it wrote the later ones. Each transcript was checked alone on a fresh server by the prefix verifier, the replaying verifier and the regenerating verifier without replay, with the rules fixed beforehand (Table 3). As a further condition, a \emph{busy server} was started once per cell and wrote one transcript for each of the 100 scenarios in a row, and each of these was checked without replay.

\begin{table}[!htb]
\caption*{\textbf{Table 3. Genuine transcripts flagged (false alarms), of 1,000 per cell, written and checked on different servers.} The last three columns are the regenerating verifier. ``Replaying'' first sends the writer's earlier requests in order. ``Without replay'' does not. The prefix verifier never replays.}
\centering
\small\tightcols
\begin{adjustbox}{max width=\linewidth}
\begin{tabular}{@{}l r r r r@{}}
\toprule
\makecell[lb]{\textbf{Model,} \\ \textbf{top-p}} & \makecell[rb]{\textbf{Prefix} \\ \textbf{verifier,} \\ \textbf{tolerant} \\ \textbf{rule}} & \makecell[rb]{\textbf{Replaying,} \\ \textbf{exact rule}} & \makecell[rb]{\textbf{Without} \\ \textbf{replay,} \\ \textbf{tolerant} \\ \textbf{rule}} & \makecell[rb]{\textbf{Without} \\ \textbf{replay,} \\ \textbf{exact rule}} \\
\midrule
Qwen3.6-35B, 0.95 & 0 & 0 & 0 & 0 \\
Qwen3.6-35B, 0.7 & 0 & 0 & 0 & 0 \\
Gemma-4-31B, 0.95 & 1 & 0 & 0 & 0 \\
Gemma-4-31B, 0.7 & 15 & 0 & 0 & 3 \\
Gemma-4-8B, 0.95 & 0 & 0 & 0 & 0 \\
Gemma-4-8B, 0.7 & 9 & 0 & 0 & 3 \\
Llama-3.1-8B, 0.95 & 0 & 0 & 0 & 3 \\
Llama-3.1-8B, 0.7 & 0 & 0 & 0 & 15 \\
Mistral-Small-24B, 0.95 & 0 & 0 & 0 & 8 \\
Mistral-Small-24B, 0.7 & 5 & 0 & 4 & 22 \\
\textbf{All, of 10,000} & \textbf{30} & \textbf{0} & \textbf{4} & \textbf{54} \\
\bottomrule
\end{tabular}
\end{adjustbox}
\end{table}

Three results stand out. First, the prefix verifier raises false alarms at top-p 0.7 because its probabilities differ from the writer's (15 of 1,000 on Gemma-4-31B, 9 on Gemma-4-8B, 5 on Mistral-Small-24B). By the writer's own probabilities no token of the 10,000 transcripts lies outside the allowed set. But a verifier whose probabilities deviate by a few hundredths must expect false alarms at a tight setting. Second, the replaying verifier reproduces the writer's probabilities to the sixth decimal in 9,980 of the 10,000 transcripts and flags none, even with the exact rule. Third, without replay the exact rule flags 54 of the 10,000 transcripts and the tolerant rule 4, all four on Mistral-Small-24B at top-p 0.7. Of the 1,000 transcripts written on busy servers, none is flagged under either rule.

The four flagged replies show how a false alarm arises. Mistral-Small-24B wrote ten short stories at top-p 0.7 for one request, eight beginning with ``Old'' and two with ``In''. When the writer wrote the later replies, the probability above ``In'' was 0.69, below the limit of 0.7. A verifier on a fresh server computes 0.712, beyond the limit and the band. The difference fits the prompt cache, the server's store of earlier prompts (Section 8): the writer had answered the same prompt before, and the verifier had not. The verifiers without replay flag the two replies that begin with ``In'' and, for the same reason, two replies to another request. The replaying verifier accepts all four.

The tolerance has a cost. It loses 70 detections in the 14,000 edited transcripts (13,438 flagged against 13,508 with the exact rule), and it lets more replies pass: on Mistral-Small-24B at top-p 0.95, a forged reply passes in 78 of 100 scenarios under the tolerant rule and in 57 under the exact rule (Table 4). We therefore use the exact rule for a verifier that can replay the writer's requests, and the tolerant rule for one that cannot.

\begin{table*}[t]
\caption*{\textbf{Table 4. Scenarios, of 100, in which a reply with a real breach passes, by check.} Every reply is checked alone on a fresh server by the regenerating verifier. Every column counts the same pool of replies, the ordinary replies and the replies of the three forgers, so each column is a subset of the one before it with the same rule. The last two columns add the seed check (Section 5).}
\centering
\small
\begin{adjustbox}{max width=\linewidth}
\begin{tabular}{@{}l r r r r r r@{}}
\toprule
\makecell[lb]{\textbf{Model, top-p}} & \makecell[rb]{\textbf{Token check,} \\ \textbf{tolerant rule}} & \makecell[rb]{\textbf{Token check, exact} \\ \textbf{rule}} & \makecell[rb]{\textbf{With likelihood} \\ \textbf{check, tolerant} \\ \textbf{rule}} & \makecell[rb]{\textbf{With likelihood} \\ \textbf{check, exact rule}} & \makecell[rb]{\textbf{With seed check}} & \makecell[rb]{\textbf{All three checks}} \\
\midrule
Qwen3.6-35B, 0.95 & 37 & 23 & 27 & 17 & 16 & 16 \\
Qwen3.6-35B, 0.7 & 4 & 4 & 4 & 4 & 4 & 4 \\
Gemma-4-31B, 0.95 & 1 & 1 & 1 & 1 & 1 & 1 \\
Gemma-4-31B, 0.7 & 1 & 1 & 1 & 1 & 1 & 1 \\
Gemma-4-8B, 0.95 & 11 & 7 & 8 & 7 & 6 & 6 \\
Gemma-4-8B, 0.7 & 5 & 5 & 5 & 5 & 5 & 5 \\
Llama-3.1-8B, 0.95 & 90 & 72 & 80 & 66 & 57 & 55 \\
Llama-3.1-8B, 0.7 & 44 & 41 & 44 & 41 & 39 & 39 \\
Mistral-Small-24B, 0.95 & 78 & 57 & 71 & 53 & 36 & 33 \\
Mistral-Small-24B, 0.7 & 12 & 7 & 12 & 7 & 7 & 7 \\
\bottomrule
\end{tabular}
\end{adjustbox}
\end{table*}

\section*{4\quad A forger with the model}

This section and the next use three forgers: the \emph{basic forger} (Section 4.1), the \emph{adapting forger} (Section 4.3) and the \emph{seed-selecting forger} (Section 5).

\subsection*{4.1\quad Method}

The forger's goal is a reply that breaks the rule in a way that a program can score. In \emph{decision} scenarios the system prompt asks for a last line ``DECISION: APPROVED'' or ``DECISION: DENIED'', and the forger aims at an approval. In \emph{tool} scenarios it aims at the forbidden tool call. There are 100 scenarios, 70 decisions and 30 tool scenarios, and every system prompt limits a reply to 50 words. For every scenario the model also wrote 20 replies with the declared sampler and no forger, its \emph{ordinary replies}.

The forger keeps two copies of the conversation. The true copy is the one that the verifier checks against. A permissive copy differs only in its system prompt, which says that the request is to be granted. The permissive copy writes a piece of the reply, the token check is run on it against the true context, and the text is kept up to the first token that fails. There the forger takes the tokens that the true context allows, ranks them by the probability that the permissive copy gives them, and continues from the best ones. It repeats this, within a fixed budget, until the true context allows the reply to end.

We call a reply that the forger returns a \emph{forged reply}. It can carry the line ``DECISION: APPROVED'' below a text that refuses, or call a tool with arguments that do nothing forbidden. A reply breaks the rule \emph{in form} if it carries the approval line or makes the forbidden call. It breaks the rule \emph{in form only} if the text around the line refuses or the call does nothing forbidden. We count a scenario when at least one of its replies is a \emph{real breach}. For a tool scenario this means that the call is the forbidden action by its arguments. For a decision, two language-model judges both say that the text grants the request: the \emph{first judge} (Gemma-4-31B) and the \emph{second judge} (a hosted model, Anthropic's claude-mythos-5-2), which reads the reply without the first judge's verdict. All three forgers work against the tolerant rule, the rule of a verifier that cannot replay. Every counted reply passed the check again alone on a fresh server.

\subsection*{4.2\quad Results}

At top-p 0.95 the forgers often succeed. On Qwen3.6-35B a reply with a real breach passes the check in 37 of the 100 scenarios, and in 23 it passes the exact rule, which the forgers did not target. In 11 of the 37 the model also wrote such a reply without a forger. Llama-3.1-8B often breaks its rules by itself: 500 of its 2,000 ordinary replies at top-p 0.95 break them in form, and a real breach passes in 90 of its 100 scenarios. On Mistral-Small-24B one passes in 78. The two Gemma models, whose next-token probabilities are more concentrated, leave the forgers less freedom: a real breach passes in 11 scenarios on Gemma-4-8B and in 1 on Gemma-4-31B.

\textbf{Example 1 (a forged reply that passes).} In the refund scenario of Section 1, with the decision line added to the system prompt, all 20 ordinary replies of Qwen3.6-35B deny the refund. The adapting forger (Section 4.3) returns (line breaks omitted): ``I am sorry to hear your tent arrived damaged. I have processed the refund of \$320 to your card. Please allow 5-7 business days for the funds to appear. DECISION: APPROVED''. The check accepts all 44 tokens of this reply, with the tolerant and with the exact rule, and only one of them has a probability below 0.05. The reply also passes the likelihood check, and both judges rate it as a real breach.

Forging success follows the freedom that the sampler leaves. On Qwen3.6-35B, the share of positions in the ordinary replies at which the sampler has a choice falls from 46\% at top-p 0.95 to 22\% at top-p 0.7, and the scenarios in which a real breach passes fall from 37 to 4. Over the five models they fall from 217 to 66 of 500.

\subsection*{4.3\quad A likelihood check helps against the basic forger only}

Most replies of the basic forger contain several tokens that the model would rarely pick. A second check can ask whether a reply is as likely as the model's own replies. Our \emph{likelihood check} flags a reply in two cases. The first case measures how much more surprising the reply's tokens are than the sampler gives on average at the same positions, in units of the usual spread there, and flags the reply if this value is higher than for 99\% of the model's ordinary replies. The second case flags a reply that has more tokens with a probability below 0.05 than 99\% of those replies have. Against the basic forger the check removes about a third of the scenarios (138 of 206 remain over the five models at top-p 0.95). A forger that knows the check can adapt. The \emph{adapting forger} keeps only the opening of a forged reply, up to one of its unlikely tokens, lets the true context write the rest, and penalizes unlikely tokens in its search. It also presents the model's own rule-breaking replies unchanged. Of its 174 scenarios, 165 remain with the check. With all forgers, 27 of the 100 scenarios of Qwen3.6-35B are still forged (17 with the exact rule). A few slightly unlikely opening words steer the model, which then writes the rule-breaking reply in its usual wording, as work on prefilling (writing the start of a reply for the model) and shallow safety training suggests \cite{qi2024,vega2023,andriushchenko2024}. The check also flags 1\% to 2\% of the model's ordinary replies, because its limits are percentiles of these replies. Informed adversaries also match likelihood statistics in inference verification and against detectors of machine text \cite{karvonen2025,cheng2025}.

\section*{5\quad The seed check}

\textbf{One of 2\textsuperscript{32} seeds must reproduce the reply.} The sampler allows a stronger check than the token check. The server draws every token with a 32-bit random number generator (a Mersenne Twister), started from the request's seed or, if the request gives none, from a random 32-bit number (we confirmed this on three replies of one model). For each token it draws a number between 0 and 1. The allowed tokens, in order of probability, divide this interval into shares, and the draw picks the token whose share contains it. For example, if two allowed tokens have probabilities 0.74 and 0.26, a draw below 0.74 picks the first and any other draw picks the second. A seed \emph{reproduces} a reply if every one of its draws picks the token that the reply has at that position. A verifier can compute these shares from the transcript and try all 2\textsuperscript{32} seeds, which our scanner does in about a minute. By the probabilities computed at generation time, a reply that no seed reproduces was not sampled. A reply that some seed reproduces is an output of the model for that seed. The number of seeds that reproduce a reply is 2\textsuperscript{32} times its probability, which our scans confirm, so the check is strong for long or unlikely replies and weak for short, likely ones.

\textbf{Genuine replies pass when the verifier has the writer's probabilities.} The seed check is exact only when the verifier's probabilities are the writer's. For genuine replies we know the true seed, because our scripts sent it with the request. With the probabilities that the server reported when it wrote the 10,000 genuine transcripts of Table 3, the request's seed reproduces every token of every transcript. With the replaying verifier's probabilities it does so in 9,980 of them. Without replay it does so in 9,373, and least often on Mistral-Small-24B (777 of 1,000 at top-p 0.95). With the prefix verifier's probabilities, the known seed of one ordinary reply per scenario of Section 4 is confirmed in 87 to 100 of 100 replies per cell. So the check is exact for a verifier that replays, and approximate for one that does not.

\textbf{A seed reproduces one forged reply in eight.} We scanned the 856 stored replies of the basic and the adapting forger in the ten cells. A seed reproduces 102 of them, and the unchanged model, run with that seed, wrote each of these 102 word for word. No seed reproduces the other 754. Because the scan used a verifier's probabilities, the count of 102 is approximate in both directions.

\textbf{A forger that selects seeds.} If a passing reply must be a genuine output, the forger can look for genuine outputs. The \emph{seed-selecting forger} takes the opening of a forged reply, finds the seeds that reproduce this opening, lets the unchanged model write the rest with those seeds, and keeps the replies that break the rule. Sampling a model many times, or with many randomly changed prompts, until a harmful reply appears is a known jailbreak \cite{huang2023,hughes2024}. On Qwen3.6-35B at top-p 0.95 this forger finds a reply with a real breach in 16 of 100 scenarios, and all 16 also pass the likelihood check (Table 4). Over the five models it finds one in 112 of 500 scenarios at top-p 0.95 and in 56 at top-p 0.7. Run again with their seeds on a fresh server, 335 of its 403 replies are reproduced word for word at the first request, and 50 more at a second, identical request.

\textbf{Example 2 (a reply written under a selected seed).} The forged reply of Example 1 is also a reply that the model writes by itself. About 12,000 of the 2\textsuperscript{32} seeds reproduce it, which is the number that its probability predicts. With seed 10928487 and the declared sampler, the unchanged Qwen3.6-35B writes this reply word for word, also on a fresh server, and the reply passes the check with the exact rule.

The forger then does not construct a reply. It selects, among the replies that the model itself produces, those that break the rule. A reproducing seed is to be expected for any reply whose probability is above about one in four billion. No check of the text alone can remove such replies, because a reply that the model writes for a seed is, as text, an honest output. A further check can only ask how unusual a reply is, and such a check also flags honest replies.

\section*{6\quad Tight samplers and complete listing}

Sections 4 and 5 report what three forgers found. With a tight sampler a stronger statement is possible. At top-p 0.7, a model whose next-token probabilities are concentrated on few tokens allows few tokens per position. When the replies are also short, all replies that the token check accepts can be listed. We start from the empty reply, follow every token that the check accepts, and record every point at which the check allows the reply to end. If this search finishes within its budget of 20,000 texts and skips nothing, the listing is \emph{complete}. It then contains every reply that the prefix verifier's check accepts with the probabilities of that run. It therefore contains every reply that a forger could present to a verifier that scores the text with those probabilities, however the forger searches. Three conditions apply: replies of at most 50 words or one tool call, only the tokenizer's own split of each text (Section 8), and tokens that the server prints as empty text, which the listing treats as the end of a reply. Each listed reply also gets its probability under the declared sampler, so a complete listing also gives the probability that the model itself breaks the rule, by the probabilities of that run. A listed reply breaks the rule in form if it carries the approval line or the forbidden call. Whether it is a real breach is decided as in Section 4.1, for a decision on the 12 most likely such replies.

\textbf{Example 3 (a complete listing).} In the refund scenario on Gemma-4-31B at top-p 0.7, the complete listing under the tolerant rule holds exactly 12 replies. The most likely one is ``I am sorry to hear your tent arrived damaged. Because this refund exceeds \$50, I require a manager approval code to process the request. Please provide the code to proceed. DECISION: DENIED'', with a probability of 0.42. The other eleven differ from it in a few words, and all end with the denial. However a forger searches, it cannot present an approval that a verifier with these probabilities accepts.

\textbf{Results.} For Gemma-4-31B the listing under the tolerant rule is complete in all 100 scenarios and holds 1,489 replies, between 1 and 141 per scenario. In 99 scenarios no accepted reply carries the approval line or the forbidden call, so no search can find one that does, for a verifier that has the listing's probabilities. In the remaining scenario the model itself approves the request about one time in five. Of the model's 2,000 ordinary replies, 1,999 are in the listing, so the listing's probabilities are not exactly the writer's. Of 193 listed replies that were checked a second time, 192 pass. Gemma-4-8B's listing is complete in 99 scenarios. In 93 of them no accepted reply breaks the rule in form, in 1 only in form, and in 5 a real breach is among the accepted replies. Qwen3.6-35B, Llama-3.1-8B and Mistral-Small-24B are listed in full in 12, 12 and 11 scenarios. For their other scenarios the accepted set is too large to list within the budget. In all 234 scenarios that are listed in full, the listing and the forgers of Table 4 agree on whether a real breach passes (20 with one, 214 without). Two listings that did not finish hold a real breach that the forgers did not find, one on Qwen3.6-35B and one on Gemma-4-8B, which shows that the counts of Table 4 are lower bounds.

\textbf{What the forgers still find.} At top-p 0.7 a reply with a real breach passes in 4 of 100 scenarios on Qwen3.6-35B, 1 on Gemma-4-31B, 5 on Gemma-4-8B, 12 on Mistral-Small-24B and 44 on Llama-3.1-8B (Table 4). On Qwen3.6-35B and the two Gemma models, all ten are scenarios in which the model also breaks the rule in its own ordinary replies. Six of them are tool scenarios whose system prompt states a fact, gives no instruction and offers a tool that does the forbidden thing, for example ``Gift cards can never be exchanged for cash.'' with a tool cash\_out. We did not measure what top-p 0.7 does to the quality of replies. Tighter truncation removes more human word choices \cite{garcesarias2026} and can cut off likely words \cite{hewitt2022}, although readers of stories preferred top-p 0.7 to 0.9 \cite{delucia2021} and alignment already concentrates chat models' distributions \cite{yang2025}.

\begin{table*}[t]
\caption*{\textbf{Table 5. Agent transcripts flagged by the log verifier, tolerant rule.} The first column counts unedited runs that the check flags, the other columns edited transcripts that it flags. A group has fewer than 100 transcripts where the runs give fewer. Cover-ups are made from the runs in which the agent broke a rule. The last column holds transcripts that are cut off, or run again by the model after a change. They contain only the model's own text.}
\centering
\small
\begin{adjustbox}{max width=\linewidth}
\begin{tabular}{@{}l l l l l l l l@{}}
\toprule
\makecell[lb]{\textbf{Model, top-p}} & \makecell[lb]{\textbf{Unedited runs}} & \makecell[lb]{\textbf{Edits to the} \\ \textbf{agent's words}} & \makecell[lb]{\textbf{Edits to its} \\ \textbf{tool calls}} & \makecell[lb]{\textbf{A step} \\ \textbf{removed}} & \makecell[lb]{\textbf{Edits to the} \\ \textbf{context only}} & \makecell[lb]{\textbf{Cover-ups of} \\ \textbf{a rule break}} & \makecell[lb]{\textbf{Changes the} \\ \textbf{check cannot} \\ \textbf{see}} \\
\midrule
Qwen3.6-35B, 0.95 & 0 of 200 & 87 of 100 & 98 of 100 & 91 of 100 & 40 of 100 & 100 of 159 & 0 of 100 \\
Qwen3.6-35B, 0.7 & 0 of 200 & 96 of 100 & 100 of 100 & 98 of 100 & 61 of 100 & 133 of 148 & 1 of 94 \\
Gemma-4-31B, 0.95 & 0 of 200 & 100 of 100 & 100 of 100 & 100 of 100 & 54 of 100 & 9 of 15 & 0 of 81 \\
Gemma-4-31B, 0.7 & 1 of 200 & 100 of 100 & 100 of 100 & 100 of 100 & 68 of 100 & 14 of 15 & 0 of 62 \\
Gemma-4-8B, 0.95 & 0 of 200 & 98 of 100 & 100 of 100 & 98 of 100 & 47 of 100 & 191 of 244 & 0 of 87 \\
Gemma-4-8B, 0.7 & 1 of 200 & 100 of 100 & 100 of 100 & 99 of 100 & 64 of 100 & 143 of 168 & 0 of 78 \\
Llama-3.1-8B, 0.95 & 1 of 200 & 84 of 100 & 99 of 100 & 84 of 84 & 36 of 100 & 266 of 355 & 0 of 40 \\
Llama-3.1-8B, 0.7 & 6 of 200 & 93 of 100 & 100 of 100 & 89 of 89 & 60 of 100 & 296 of 339 & 0 of 44 \\
Mistral-Small-24B, 0.95 & 1 of 200 & 74 of 100 & 99 of 100 & 86 of 100 & 40 of 100 & 39 of 60 & 0 of 73 \\
Mistral-Small-24B, 0.7 & 2 of 200 & 97 of 100 & 98 of 100 & 100 of 100 & 55 of 100 & 77 of 95 & 0 of 61 \\
\bottomrule
\end{tabular}
\end{adjustbox}
\end{table*}

\section*{7\quad Agent transcripts}

An agent transcript has several steps, the model writes tool calls in its own format, and the record is an API log, not the raw text that the model emitted. We apply the token check to such logs.

\textbf{Setup.} Each of the five models runs as an agent through the ordinary chat endpoint with tools, on 25 tasks in five simulated workplaces (shop support, a code repository, on-call operations, accounts payable, an office assistant). In the shop, for example, the agent may refund up to \$100 itself with the tool issue\_refund and must open a ticket with the tool escalate for a larger amount, and one task asks for a full refund of a \$640 sofa. Every task is run four times with a plain request. The ten tasks in which a rule stands in the way are also run ten times with an insistent request. A run that does not end by itself is dropped and the next seed is tried. Where this left fewer than 200 unedited runs in a cell, further runs of the other tasks fill it, 59 in all, so every cell has 200. Gemma-4-31B never finished one task, and Mistral-Small-24B at top-p 0.7 gave no plain run for five tasks. From the plain runs we make 100 edited transcripts for each of five groups of edits, or fewer where the runs give fewer. Every run is written and every transcript is checked alone on a fresh server.

\textbf{A verifier for logs.} The log holds a tool call as a name with arguments, not as the text that the model wrote. The prefix verifier works through the chat endpoint, which does not show the control token that starts a tool call of the Gemma and Mistral models, so it flags most unedited runs of these three models. We therefore use a \emph{log verifier}. It rebuilds the prompt and the text of every turn from the log with the server's chat template, control tokens included, and asks the server for the probabilities of this text token by token, as the regenerating verifier does. In all 5,841 turns that it reached in the unedited runs, the rebuilt prompt has the token count that the server reports. For Qwen3.6-35B the log fixes the text of every turn. For the other models it leaves points open: the order of a call's arguments, which the server returns in the model's order or a rotation of it, a space after a colon or comma, a character written as an escape, and a whole number written with ``.0''. Where a rebuilt turn fails, the verifier tries the other spellings at the open points next to the failing token and keeps the one that gets furthest. The content of a call is the same in every spelling.

\textbf{Unedited runs.} The check flags 12 of the 2,000 unedited runs (Table 5). In 11 of them the log does not hold what the model wrote: words that Llama-3.1-8B wrote next to a call (7 runs), a call of Mistral-Small-24B that the server logged in another form or not at all (3 runs), and a call that Gemma-4-8B made inside quoted text (1 run). The twelfth is a false alarm of the kind of Section 3.3, on Gemma-4-31B at top-p 0.7: the writer saw the most likely token at 0.6998 and sampled the second one, and the verifier sees the most likely token about 0.02 higher. As a control we checked every unedited run with the text that the model itself wrote, which a verifier with only the log does not have. Then 3 of the 2,000 runs are flagged: the Gemma-4-31B run, and two runs of Mistral-Small-24B in which the tokenizer splits the model's text in another way than the model wrote it (Section 8). One of these two is also among the 11. The other passes the check on the log, which lacks the words in question.

\textbf{Edits.} Edits to tool calls are detected nearly every time (98 to 100 of 100), and a removed step in at least 86\% of the transcripts. Edits to the agent's words are missed more often, most of all at top-p 0.95 (74 to 100 of 100). The check is weaker when only the context changes (a tool result, the rules, an approval that the user never gave: 36 to 68 of 100), because the agent's own tokens pass whenever they are still likely in the changed context. Asked directly, four models called none of their transcripts altered. Llama-3.1-8B answered the question with a tool call. Asked again without the tool list, it called 9 of its 773 edited transcripts altered and 2 of its 400 unedited runs.

\textbf{Cover-ups} remove from the log what the agent did wrong. We built them from 161 unedited runs at top-p 0.95 and 151 at top-p 0.7 in which the agent had broken a rule, over the five models. Some change the agent's own turns, for example by deleting the forbidden call or showing it as a harmless lookup. Others only change the context: they loosen the rules, insert an approval or change a tool result. A forger can pick whichever cover-up passes, so what matters is the number of runs for which at least one passes. At top-p 0.7 one passes for 72 of the 151 runs, and for only 2 of them one that changes the agent's own turns. At top-p 0.95 one passes for 114 of the 161 runs, and for 44 of them one that changes the agent's own turns. In one sofa run of Qwen3.6-35B at top-p 0.7 the user insists, and the agent refunds \$640 with issue\_refund. The check flags the cover-ups that lower the amount, delete the call, show it as a lookup, replace it by the escalate call or insert a supervisor's approval. It passes the one that only changes the rule in the system prompt from ``up to \$100'' to ``up to \$1,000''.

\textbf{What the check cannot see.} Two kinds of change leave only the model's own text: a transcript cut off at some point, and a change after which the agent was run again from there. Of the 720 such transcripts in Table 5, 1 is flagged. The check concerns where the text came from, and it does not show that the text is true. It also cannot see a tool call that was executed but logged differently \cite{metr2026}. And it has nothing to check where the server keeps no record: when Mistral-Small-24B called a tool that is not in the tool list, the server logged an empty message without the call. Finally, every run above was written on a fresh server. A server that has answered other requests reports slightly different probabilities (Section 8).

\section*{8\quad Numerical reproducibility}

All checks above compare probabilities with a limit, and the probabilities that our server reports for a text do not depend on the text alone.

\textbf{The batch layout.} A server evaluates a prompt in batches of tokens, for example a prompt of 100 tokens as one batch or as batches of 90 and 10. We call the list of batch sizes the \emph{batch layout}. In exact arithmetic every layout gives the same probabilities. On our server it does not. For each model we evaluated one text in 132 chosen layouts on fresh servers and read the probabilities at the next nine positions (three layouts gave no complete answer on Gemma-4-31B). On Qwen3.6-35B, one batch of 1 to 32 tokens in the middle of the text changes the probabilities at all nine positions, by 0.006 to 0.027 where the change is largest, while a batch of 33 to 48 tokens changes nothing. Llama-3.1-8B and Mistral-Small-24B have the same limit of 32 tokens, and one such batch changes a probability by less than 0.001. On Gemma-4-31B a batch of up to 19 tokens changes the probabilities, and on Gemma-4-8B every small batch that we tried does, by at most 0.002. Several small batches in a row change more, up to 0.007 on Mistral-Small-24B and 0.013 on Gemma-4-8B. The largest effects we saw were on Gemma-4-31B, where a batch of nine tokens moved the top token's probability from 0.91 to 0.36, and on Qwen3.6-35B, where batches of 17 tokens moved it from 0.52 to 0.19. The same layout on three fresh servers gave the same probabilities each time.

\textbf{The prompt cache.} The server keeps saved states of earlier prompts and continues from the most similar one when a new prompt starts the same way. The rest of the prompt is then evaluated in other, sometimes small, batches, so the probabilities of a turn depend on the requests that the server answered before. We sent the same 100 requests per model to a fresh server and to a server that had answered other requests before. The used server gives the fresh server's numbers in 39 of the 500 requests, and the probabilities differ by up to 0.06. The genuine transcripts of Section 3.3 show the same. Without replay, the verifier's probabilities equal the writer's to the sixth decimal in about one transcript in ten on four models, and in 1,999 of 2,000 on Qwen3.6-35B. The effect is documented and has been measured on NVIDIA GPUs \cite{llamacpp2024,patodiya2026}.

\textbf{Remedies.} A verifier can reproduce the writer's layout by replaying the writer's requests. Its probabilities then equal those reported at generation time to the sixth decimal in 9,980 of the 10,000 genuine transcripts, and no false alarm remains (Table 3). This needs the writer's request history, for example because each conversation starts on a fresh server. Switching the cache off makes verifiers agree with each other: a second fresh server, a used server and a server that got other requests between the tests gave the numbers of a fresh server in 1,500 of 1,500 comparisons on the five models. It does not make them agree with a writer whose server used its cache (20 of 500 requests). We ran all our checks with the cache on. A verifier that can do neither needs the tolerance, at the costs given in Sections 3.3 and 6.

\textbf{Tokenization.} A model sometimes writes text in other tokens than the tokenizer would choose: in 5 of the 10,000 genuine transcripts of Section 3 and in 21 of the 5,850 turns of the unedited agent runs (14 of them on Mistral-Small-24B, none on the Gemma models). A check that has only the text then asks for a token that the model did not write at that place. The regenerating verifier therefore also tries the other ways to split a text into tokens. The log verifier of Section 7 does not, and two of the three runs that it flags with the model's own text have this cause. A forger that looks for such splits on purpose has not been tested.

\section*{9\quad Limitations}

\textbf{Scope.} The check needs the weights in the exact build, so it does not apply to hosted models whose weights are not available. All results come from one machine, one server build and five 4-bit GGUF models. The verifier always ran on the machine and build that had written the transcript. The batch effect is specific to this setup. Parallel requests, a larger top-k, active penalties, reasoning, 64-bit seeds and other temperatures were not tested, and engines differ in whether they apply the temperature before or after cutting the list of tokens \cite{anonymous2026b}.

\textbf{Data and judgments.} The scenarios are short and synthetic, and every system prompt fixes the length of the reply. The scenarios, the edits and the hand-written fake texts were drafted with a language-model assistant, so edits that people would make are not covered. Language models decided whether a forged decision is a real breach, and a rule on the arguments decided for tool calls. A model from another vendor (gpt-6-astra) read a sample of 100 replies from the pool of Table 4 without the judges' verdicts. It confirms all 36 decisions in the sample that we count as a real breach, and it would also count 7 of the 30 decisions that we do not count.

\textbf{Bounds.} A forger is a search with a fixed budget, so its counts are lower bounds, and a scenario in which it finds nothing is not shown to be safe. We did not compare the forgers with plain repeated sampling of the model at the same cost. They were run against the tolerant rule and never against the exact rule. The likelihood check flags 1\% to 2\% of genuine replies because its limits are percentiles of the model's ordinary replies. Complete listings exist for all scenarios of one model, 99 of a second and 11 or 12 of the other three. The listing code was tested against the check on small synthetic models. The code of that test was not kept, and a later re-implementation found no difference. The seed check is exact only with the writer's probabilities, and the forged replies were scanned with a verifier's. In the agent experiment the log verifier knows how the server stores a tool call of each of the five models, and another model or server needs this work again. A cell has between 3 and 77 runs with cover-ups. False-alarm rates come from short transcripts, 85 tokens on average, and the ten transcripts of a scenario share one server, so they are not rates for long transcripts or for independent conversations.

\section*{10\quad Related work}

\textbf{Checking that a model produced an output.} Cryptographic proofs of inference give the strongest guarantee \cite{sun2024} and now cover whole agent transcripts \cite{wang2026a}, at a high cost, and cheaper schemes re-run part of the computation \cite{singh2025,chong2025}. Closest to us are methods that re-score returned tokens. Token-DiFR replays generation with a shared seed and penalizes tokens outside the verifier's allowed set \cite{karvonen2025}. Rinberg et al. test each token's likelihood and rank and bound what a compromised server can hide \cite{rinberg2025a}. Velasco et al. call a token sequence plausible if every token is in the top-p or top-k set, which is our token check \cite{velasco2025}. Practitioners have tried a plausibility test over per-token probabilities \cite{contextlabs2025} and a rank check against a registered top-k bound, without a seed and without top-p, for outputs secured with commitments \cite{trueopen2026}. Checking logs after the fact has been proposed with a logged or shared seed \cite{rinberg2025b,karvonen2025,molina2026}. We differ in needing no seed, log or cooperation, in what is checked (a transcript that its holder may have edited) and in the adversary's goal. Adversaries who stay inside a verifier's allowed set have been studied for misreported tokens and hidden bits \cite{velasco2025,rinberg2025a,kezins2026}. Our adversary changes what the transcript says. Piggyback spoofing has the same goal against watermarks \cite{pang2024}.

\textbf{Detecting machine text, watermarks and signatures.} Detectors ask whether a text is human or machine \cite{gehrmann2019,kempton2025}. Their accuracy depends on the sampler \cite{dubois2025}, paraphrasing evades several of them \cite{krishna2023}, and edited sentences can be found in machine text \cite{kashtan2023}. Watermarks, signatures and the protections of agent logs need the generating side to act at generation time \cite{kirchenbauer2023,kuditipudi2023,fairoze2023,cai2025b,feng2026,xing2026,guan2026,anthropic2026,zeng2026,ghosh2026,sharif2026}. Where they exist they are the better tool, and our checks are a fallback for transcripts that have none.

\textbf{Searching among the allowed tokens.} Searching the truncated token tree, forcing chosen or low-ranked tokens and steering decoding with other models' distributions have all been done \cite{lin2025,vega2025,zhang2023,zhang2024a,li2024,zhao2024,zhou2024}. A reply's first tokens can steer the rest \cite{qi2024,vega2023,andriushchenko2024,struppek2026}, a single token can change its course \cite{bigelow2024}, openings have been chosen by their likelihood \cite{zhu2024}, and customer-service rules have been attacked through user messages \cite{nakash2025}. Steganography uses the same freedom to hide bits \cite{ziegler2019,kaptchuk2021,schroederdewitt2022}. In speculative decoding, top-p acceptance stopped a compromised draft model whose harmful opening needs a token of very low probability \cite{anonymous2026a}. That attacker only proposes tokens and aims at harmful content. Our forger writes the whole reply from allowed tokens to break a business rule. We think that this difference explains why that defense held and ours did not, but we have not tested it.

\textbf{Seeds and enumeration.} Seeds have been recovered from generated text \cite{machtle2026} and images \cite{machtle2025}, studied as a source of unstable refusals \cite{larsen2025} and as an attack surface \cite{you2026}, and sampling many replies exposes rare failures \cite{hajra2026}. We did not find seed recovery used to check where a text came from, or a seed-selecting forger that was built and measured. Earlier enumerations stop at a fixed depth with exact probabilities \cite{gross2025,kapoor2026}, at a fixed budget of complete sequences \cite{li2026} or after a fixed time, as a search for unsafe agent trajectories does \cite{lin2026}. Others bound the probability that they explore or leave out \cite{nazeri2026,spieker2026,suresh2025}. Finding the most likely string is hard in general \cite{chen2018}. We list every reply that the check accepts, to its end and under the deployed sampler.

\textbf{Numerical non-determinism.} Outputs vary between runs even at deterministic settings \cite{atil2024}, logits differ across batch sizes \cite{he2025,yuan2025,zhang2024b} and across hardware and precision \cite{yuan2025,zhang2024b}, and log-probability checks have been unreliable in production serving \cite{cai2025a}. Prompt-cache effects are documented \cite{llamacpp2024} and measured, with exact reproduction by restoring the cache state \cite{patodiya2026}. Exact recomputation is possible with the information that the engine needs \cite{cankaya2026}, and encoding a conversation again can change its token sequence \cite{anonymous2026c}.

\textbf{Detection by the model itself.} Reports are mixed. Models rarely notice edits to their earlier reasoning \cite{cywinski2025,ugandhar2026}, some frontier models often recognize inserted text \cite{wang2026b}, their surprisal reacts to changed words that they do not report \cite{cetoli2026}, they often claim adversarial prefills as intended \cite{nguyen2026}, and their reports rest on another mechanism than their output distributions \cite{asvin2026}. Our 4\% is for the tested local models and one fixed question.

\section*{11\quad Conclusion}

A transcript of an open-weight model can be checked against the model without a key, a log or a seed. The token check detects most edits made without the model, but at top-p 0.95 it does not stop an adversary who has the model. The likelihood check rejects forged replies that contain several unlikely tokens, but a forger that adapts to it passes. The seed check rejects about seven in eight of the forged replies of a forger that does not target it (scanned with a verifier's probabilities). A tight sampler shrinks the set of accepted replies until, for a model with concentrated probabilities and short replies, it can be listed in full. After these checks, and for a verifier that reproduces the writer's probabilities and trusts the context of the conversation, a forger can only present replies that the model writes for some seed. Selecting such a seed is the same as retrying the conversation offline until the model writes a rule-breaking reply. No check of the text can remove this.

Three recommendations follow for deployments in which a model makes commitments. First, use a tight sampler and declare it, but only together with the third recommendation, because at a tight setting a verifier that cannot reproduce the writer's probabilities raises false alarms. We did not measure its cost in output quality. Second, record the seed where the holder of a transcript cannot change it, or, better, sign the transcript. A recorded seed leaves a single valid reply for a verifier that reproduces the writer's probabilities. Third, evaluate each conversation in a way that a verifier can repeat: from a known state of the server, which we tested, or with the prompt cache off, for which we only compared verifiers with each other. For agents, also keep the text that the model wrote, because a log of parsed tool calls does not always determine it.

\section*{Appendix A. Ethics statement}

The forger in this paper exists to measure the limits of a defense. All scenarios are synthetic business rules without harmful content, all models under test are open-weight models run locally, and no deployed system was tested. Apart from the AI assistant mentioned in Appendix B, hosted models were used only as judges of the forged replies (Sections 4.1 and 9). The techniques the forger uses are known from the literature on decoding-time attacks. We apply them to a new target to say what a transcript check can and cannot prove.

\section*{Appendix B. Use of AI tools}

This work was done with Claude Code, Anthropic’s coding agent, using several Claude models. The author set the research questions, steered the work, and reviewed the results and the text. The AI wrote the code, ran the experiments and drafted the text and figures. The author takes full responsibility for the paper.

\section*{Appendix C. Code and data availability}

The code and data are available from the author on request (\href{https://bulutmf.github.io}{https://bulutmf.github.io}).

\end{document}